\documentclass[aps,prl,reprint,twocolumn,superscriptaddress]{revtex4-2}
\usepackage{bbold}
\usepackage{amsmath,amsfonts,amsmath,mathtools,bbm,bm, amssymb}
\usepackage{graphicx}
\usepackage{comment}
\usepackage{tikz}
\usepackage{ragged2e}
\usepackage{caption}
\DeclareCaptionJustification{justified}{\justifying}
\usepackage{subcaption, stackengine}

\usepackage{braket}
\usepackage[colorlinks,linkcolor=blue,urlcolor=blue,citecolor=blue]{hyperref}
\usepackage[all]{hypcap}

\usepackage{lipsum}
\usepackage{blindtext}
\usepackage{enumitem}
\usepackage{xcolor}
\usepackage[normalem]{ulem}
\usepackage{orcidlink}

\usepackage{float}
\usepackage{array}
\setcitestyle{numbers,square}

\newcommand{\ee}{\mathrm{e}}
\newcommand{\ii}{\mathrm{i}}
\newcommand{\dd}{\mathrm{d}}

\newcommand{\rt}{\pi}
\newcommand{\pd}{\partial_x^{m+1}}

\graphicspath{{Figure/PNG/}{Figure/PDF/}{Figure/EPS/}{Figure/TEX/}{Figure/}}

\newcommand\mydots{\hbox to 1em{.\hss.\hss.}}

\usepackage{titlesec}
\titleformat{\section}[runin]
  {\it}{}{1em}{\phantomsection}[]
\titleformat{\subsection}[runin]
  {}{}{1em}{\phantomsection\underline}[---]

\begin{document}

\title{Universal multi-time correlations in non-conventional fluctuating hydrodynamics}

\newcommand{\TUM}{Technical University of Munich, TUM School of Natural Sciences, Physics Department, 85748 Garching, Germany}
\newcommand{\MCQST}{Munich Center for Quantum Science and Technology (MCQST), Schellingstr. 4, 80799 M{\"u}nchen, Germany}

\author{Arnau Lira-Solanilla~\orcidlink{0009-0000-1681-9334}}
\email{lirasola@thp.uni-koeln.de}
\affiliation{Institut f\"ur Theoretische Physik, Universit\"at zu K\"oln, Z\"ulpicher Stra{\ss}e 77, 50937 Cologne, Germany}

\author{Leonardo Biagetti~\orcidlink{0009-0009-4170-8447}}
\email{lbiagett@thp.uni-koeln.de}
\affiliation{Institut f\"ur Theoretische Physik, Universit\"at zu K\"oln, Z\"ulpicher Stra{\ss}e 77, 50937 Cologne, Germany}

\author{Michael Knap~\orcidlink{0000-0002-7093-9502}}
\email{michael.knap@ph.tum.de}
\affiliation{\TUM}
\affiliation{\MCQST}

\author{Silvia Pappalardi~\orcidlink{0000-0001-6931-8736}}
\email{pappalardi@thp.uni-koeln.de}
\affiliation{Institut f\"ur Theoretische Physik, Universit\"at zu K\"oln, Z\"ulpicher Stra{\ss}e 77, 50937 Cologne, Germany}

\date{\today}

\begin{abstract}
Time-ordered multi-time correlators characterize nonlinear response and higher-order fluctuations in quantum many-body systems and are now directly accessible in a variety of experimental platforms. At late times, multi-time cumulants of conserved densities are governed by classical hydrodynamics and display universal behavior, as recently obtained using effective field theory. Here, we show how to derive this behavior for time-ordered correlations directly from fluctuating hydrodynamics, beyond ordinary diffusion and for generic non-Gaussian initial states. As an illustrative example, we consider systems that conserve multipole moments of a charge, which exhibit subdiffusive hydrodynamics. We determine the universal decay of generic time-ordered multi-time cumulants of the local charge and the full scaling function of the three-point correlator, in which initial-state cumulants enter at the same order as the transport nonlinearities. We test our findings using classically simulable automaton circuits with dipole and quadrupole conservation.
\end{abstract}

\maketitle
\let\SMaddcontentsline\addcontentsline
\renewcommand{\addcontentsline}[3]{}

\section{Introduction.}

Correlations of physical observables at several different times have become a central probe of many-body dynamics. They encode the structure of the full eigenstate thermalization hypothesis beyond two-time functions~\cite{Foini2019,Pappalardi2022,Wang2026}, and out-of-time-ordered
correlators (OTOCs) diagnose chaos and scrambling~\cite{Kitaev2015,Maldacena2016,Hosur2016}. At late times, these correlations are governed by universal behavior.  Thermalization of isolated many-body systems~\cite{Deutsch1991,Srednicki1994,Rigol2008,Polkovnikov2011,DAlessio2016} erases most microscopic details, and the remaining slow dynamics is dictated by the conserved charges, and hence by the symmetries of the system. Hydrodynamics is the phenomenological approach that captures this
universality~\cite{Landau1959,Kadanoff1963,Forster1975,Kovtun2012,Lucas2018,Bertini2021}. The emergence of hydrodynamics is now experimentally probed in several different systems, from diffusion and subdiffusion in Fermi--Hubbard systems~\cite{Brown2019,Nichols2019,GuardadoSanchez2020} to full counting statistics and anomalous transport in quantum spin systems~\cite{Joshi2022,Wei2022,Wienand2024,Rosenberg2024}. 
Nonlinear spectroscopy of quantum
materials~\cite{Orenstein2012,Woerner2013,Lu2017,Mahmood2021, Zhang2024} can also now probe transport beyond linear response and multi-time correlators. 

Within hydrodynamics, time-ordered multi-time cumulants and nonlinear response are controlled by the density dependence of the mobility $\sigma$ and the susceptibility $\chi$.

For diffusive
systems, these multi-time cumulants were recently shown to decay with universal
exponents and scaling functions~\cite{Delacretaz2024}, using the
Schwinger--Keldysh effective field theory (EFT) of
hydrodynamics~\cite{Crossley2017,Glorioso2018}. A scaling argument suggests
that, in one dimension for a general dynamical exponent $z$, the time-ordered
$k$-point cumulants of a conserved density $n$ decay as~\cite{Delacretaz2024}
\begin{equation}
    \langle n(t_k)\cdots n(t_1)\rangle_c\sim t^{-(k-1)/z} .
    \label{eq:heart}
\end{equation}
In statistical physics hydrodynamic fluctuations are most often
formulated as a stochastic continuity equation~\cite{Eyink1996}, which is turned into a field theory by the Martin--Siggia--Rose
(MSR) construction~\cite{MSR1973,Janssen1976,DeDominicis1976}. 
Within this approach, however, universal multi-time correlations have not been fully determined.

In this work we extend the MSR approach to multi-time correlations beyond ordinary diffusion and away from the stationary state, which provides a route from fluctuating hydrodynamics to time-ordered multi-time correlators.
 
As an illustrative example, we apply this approach to systems that conserve
higher multipole moments of a charge~\cite{
Gromov2020fracton,Feldmeier2020anomalous}. They are realized in synthetic
quantum matter~\cite{GuardadoSanchez2020}. Systems with multipole conservation display subdiffusive
hydrodynamics~\cite{Gromov2020fracton,Feldmeier2020anomalous,Iaconis2021,Burchards2022,Guo2022fracton,Hart2022hidden,Han2024scaling,Meerson2024relaxation, Zerba2025},
whose field theory is known both as a Schwinger--Keldysh
EFT~\cite{Gromov2020fracton} and in MSR form~\cite{Guo2022fracton}. Their
multi-time correlations have so far remained unexplored.
To fill this gap, we derive the associated MSR action, where the nonlinear
vertices follow from expanding the chemical potential $\mu$ and the mobility $\sigma$ around the background
density~\cite{Chao2021}.
Non-equilibrium initial states are included as forcing terms localized at the initial time, which hence enter the MSR action: the initial state variance modifies the Gaussian propagator, while higher initial state cumulants act as additional interaction vertices. The multi-time correlators then follow from tree-level diagrams obtained in perturbation theory. In particular, for systems that conserve the
first $m$ multipole moments, we find the predicted
decay of Eq.~\eqref{eq:heart} with dynamical exponent $z=2(m+1)$, and obtain the full scaling function of the
three-point correlator. Our approach
is related to macroscopic fluctuation theory~\cite{Bertini2015, Meerson2024relaxation}, which is
built on the same action but evaluates it at its saddle point; here, instead,
both the transport nonlinearities and generic non-Gaussian initial states enter
perturbatively, as vertices of a diagrammatic expansion.

As a result, the three-point function depends on how the system is prepared. For a thermal state the initial cumulants are tied to thermodynamic quantities, and the correlator is stationary and symmetric under time reversal, while for a generic product state it is not.
This is relevant in practice, since numerical simulations and experiments typically start from product states rather than from the stationary one. We confirm these results with a classically simulable stochastic automaton circuit with dipole- ($z=4$) and quadrupole-conserving ($z=6$) dynamics, for correlators at up to four times.

\section{Multipole-conserving systems and fluctuating hydrodynamics.}

We consider the nontrivial example of a one-dimensional fracton fluid, in which every individual term of a chaotic local many-body Hamiltonian conserves the moments of the charge up to order $m$~\cite{Gromov2020fracton, Feldmeier2020anomalous}. 

We write the density of the locally conserved U(1) charge as $\bar n+n(x,t)$, where
$\bar n$ is the uniform background density and $n$ the fluctuation around it. The multipole conservation can then be written as
\begin{equation}
    \frac{\dd}{\dd t}\int\dd x\,x^p\,n = 0
    \label{eq:multipole_conservation}
\end{equation}
for all $p\le m$. This requires the current to enter through $m+1$ derivatives~\cite{Gromov2020fracton,Feldmeier2020anomalous},
\begin{equation}
\begin{split}
    &\partial_t n+(-1)^m\pd J=0,\\
    &J=-\sigma\,\pd\mu+\sqrt{2T\sigma}\,\eta ,
\end{split}
    \label{eq:FH}
\end{equation}
with white noise $\langle\eta\eta\rangle=\delta(x-x')\delta(t-t')$. The mobility $\sigma$ and the chemical potential $\mu$ are functions of the local
density $\bar n+n$. On hydrodynamic scales we assume local equilibrium, for which the statistics of density profiles is given by the Gibbs weight $\ee^{-F/T}$ of a local free energy $F=\int\dd x\,f(\bar n + n)$. The fluctuation-dissipation relation fixes the noise and makes $\ee^{-F/T}$ stationary. The current is driven by gradients of the chemical potential $\mu=\partial f/\partial n$, with a density-dependent mobility $\sigma$.
The susceptibility $\chi=(\partial^2f/\partial n^2)^{-1}$ defines the diffusivity $D=\sigma/\chi$. A bar denotes a coefficient evaluated at the background density and a prime its density derivative there, e.g. $\bar\sigma=\sigma(\bar n)$ and $\sigma'=\partial\sigma/\partial n|_{n=0}$. The equilibrium fluctuations are then $\langle n(x)n(x')\rangle=T\bar\chi\,\delta(x-x')$.

Here, we consider dynamics starting at $t=0$ from a product state in discretized space $P_0=\prod_xP_{0,x}$, which need not be stationary, with mean density $\bar n$ and single-site cumulants $c^0_j$.
The initial condition enters through an effective forcing term
\begin{equation}
    \partial_t n+(-1)^m\pd J\,\theta(t-0^+)=n_0(x)\,\delta(t-0^-),
    \label{eq:forcing}
\end{equation}
where $n_0(x)$ is the initial fluctuation: the initial density drawn from $P_0$ minus its mean $\bar n$.

\section{Nonlinear MSR action.}
We now use the Martin--Siggia--Rose (MSR) construction~\cite{MSR1973,Janssen1976,DeDominicis1976,Hertz2017path} to define the field theory associated with the stochastic equation~\eqref{eq:forcing}.
One enforces Eq.~\eqref{eq:forcing} with a response field $\rt$ and integrates over the noise $\eta$ and over the initial field $n_0$, see supplemental material \cite{SM}, resulting in
\begin{equation}
\begin{split}
    S&=\int_0^\infty\!\!\dd t\!\int\!\dd x\,\mathcal L
    -\int\dd x\sum_{j\ge2}\frac{c^0_j}{j!}\,\rt(x,0)^j ,\\
    \mathcal L&=\rt\,\partial_t n
    +\sigma\,(\pd\rt)\,(\pd\mu)
    -T\sigma\,(\pd\rt)^2\\
    &=\mathcal L_2+\mathcal L_3+\mathcal L_4+\dots ,
\end{split}
    \label{eq:S}
\end{equation}
where $\mathcal L_k$ collects the terms of order $k$ in the fields. Compared with the stationary action, the time integral starts at $t=0$, and the average over the factorized initial state turns every initial cumulant into a vertex at $t=0$.

The prescription to obtain the vertices is to keep the chemical potential $\mu$ in Eq.~\eqref{eq:S} and to expand it, together with the mobility, in the fluctuation $n$: $\sigma\simeq\bar{\sigma}+\sigma'n$ and $\mu\simeq\bar\mu+n/\bar{\chi}-\chi'n^2/(2\bar{\chi}^2)$. To quadratic order one finds the Gaussian Lagrangian~\cite{Gromov2020fracton,Guo2022fracton}
\begin{equation}
    \mathcal L_2=\rt\,\partial_t n+\bar{D}(\pd\rt)(\pd n)-T\bar{\sigma}(\pd\rt)^2 ,
    \label{eq:L2}
\end{equation}
and to cubic order
\begin{multline}
    \mathcal L_3=-T\sigma' n(\pd\rt)^2+D' n(\pd n)(\pd\rt)\\
    -\bar{D}\frac{\chi'}{\bar{\chi}}(\pd\rt)\Big[\frac12\pd(n^2)-n\,\pd n\Big] ,
    \label{eq:L3}
\end{multline}
where the term in square brackets reduces to $(\partial_x n)^2$ for dipole conservation~\cite{Guo2022fracton} and vanishes for $m=0$. 
Only two of the three couplings are independent, since $D(n)=\sigma(n)/\chi(n)$ gives
$\chi'/\bar{\chi}=\sigma'/\bar{\sigma}-D'/\bar{D}$. 
Crucially, replacing $\sigma\,\pd\mu$ by $D\,\pd n$, as often done for ordinary diffusion, does not produce the correct vertex structure, since the square bracket in Eq.~\eqref{eq:L3} would not be produced and the MSR action would not be time-reversal symmetric. By contrast, the two prescriptions are equivalent for purely diffusive systems at $m=0$.

The bulk vertices have to be considered together with the vertices of the initial state $-\frac{c^0_j}{j!}\rt^j(x,0)$. They are obtained from the cumulant generating function of $P_0$, $\langle\ee^{\rt(x,0)\,n_0(x)}\rangle = \exp\big[\sum_{j\ge1}c^0_j\,\rt(x,0)^j/j!\big]$, which defines the cumulants $c^0_j$ of the initial state. The term with $j=1$ vanishes as $n$ are the fluctuations about the background density.
The Gaussian part gives the response function
$G_k(t,t')=\theta(t-t')\,\ee^{-\bar Dk^z(t-t')}$, so that modes relax subdiffusively
with rate $\bar Dk^z$ and
$z=2(m+1)$~\cite{Feldmeier2020anomalous,Gromov2020fracton}. It further gives
$\langle\rt\rt\rangle=0$ and the correlation function \cite{SM}
\begin{multline}
    C_k(t,t')=T\bar{\chi}\big(\ee^{-\bar{D}k^z|t-t'|}-\ee^{-\bar{D}k^z(t+t')}\big)\\+c^0_2\,\ee^{-\bar{D}k^z(t+t')} ,
    \label{eq:C}
\end{multline}
where the first term is generated by the noise and the second by the initial fluctuations (see End Matter). For a thermal initial state, $P_0\propto\ee^{-F/T}$, which is a product over sites as $F$ is local, the initial cumulants are those of the stationary distribution, $c^0_2=T\bar{\chi}$ and $c^0_3=(c^0_2)^2\chi'/\bar{\chi}$, and the dynamics is stationary.

\section{Multi-time correlators and scaling.}
We characterize the nonlinear dynamics through connected time-ordered correlators of the density, $\langle n(x_{k-1},t_{k-1})\cdots n(x_1,t_1)\,n(0,0)\rangle_c$ with $t_{k-1}>\dots>t_1>0$. 
At leading order, this object is given by connected tree-level diagrams with $k$ external legs. Each leg contributes a factor $t^{-1/z}$, and translation invariance removes one of them, since the correlator depends only on the $k-1$ relative positions, which gives $(t^{-1/z})^{k-1}$.

As a result, the connected correlator takes the following universal scaling form
\begin{multline}
    \big\langle n(x_{k-1},t_{k-1})\cdots n(x_1,t_1)\,n(0,0)\big\rangle_c =\\
    \frac{1}{(\bar{D}\bar t)^{(k-1)/z}}\;g^{(m)}_k\!\left(\frac{t_1}{t_{k-1}},\dots,\frac{t_{k-2}}{t_{k-1}};\xi_1,\ldots,\xi_{k-1}\right),
    \label{eq:scaling}
\end{multline}
where $\bar t=[(t_{k-1}-t_{k-2})\cdots(t_2-t_1)\,t_1]^{1/(k-1)}$ is the geometric mean of the time differences~\cite{Delacretaz2024}, $\xi_i=x_i/(\bar{D}t_i)^{1/z}$, 
and $g^{(m)}_k$ is a smooth function of the time ratios and of the rescaled
positions $\xi_i$, which depends on the order $m$ of the multipole conservation.
On site, $\xi_i=0$, it is a function of the time ratios alone.

Equation~\eqref{eq:scaling} has the same structure as the scaling form of diffusive systems~\cite{Delacretaz2024}, which is recovered for $m=0$ and a thermal initial state. Our results extend Ref.~\cite{Delacretaz2024} as follows: 
First, we derive the scaling from the action Eq.~\eqref{eq:S} for general $z$. Second, $g^{(m)}_k$ is not just the diffusive function with a different exponent, but rather depends on $m$ through the additional vertex of $\mathcal L_3$ and on the initial state through the cumulants $c^0_j$. 

Let us now discuss the consequences of Eq.~\eqref{eq:scaling}. At equally spaced times, $t_j=jt$, it predicts the hydrodynamic tails of Eq.~\eqref{eq:heart} for $c_k(t)\equiv\langle n(0,(k-1)t)\cdots n(0,t)\,n(0,0)\rangle_c$. At unequal times, it gives the full scaling function. The amplitudes, and the shape of $g^{(m)}_k$, depend on the initial state, on the nonlinear couplings, and on the order $m$ of multipole conservation. As a simple case, let us consider the two-point function, which  is controlled by the initial variance $c^0_2$ alone, independently of whether the initial state is stationary or not, cf.\ Eq.~\eqref{eq:C}.
For the third order, the scaling function
$g^{(m)}_3$ follows from a single insertion of either the initial vertex $c^0_3$ or one of the bulk vertices of $\mathcal L_3$ and takes the general form
\begin{multline}
    g^{(m)}_3(t_1/t_2,\xi_1,\xi_2)=c^0_3\,g^{(m)}_{c_3}
    +c^0_2T\bar{\chi}\Big(\frac{\sigma'}{\bar{\sigma}}g^{(m)}_{\sigma'}+\frac{\chi'}{\bar{\chi}}g^{(m)}_{\chi'}\Big)\\
    +(c^0_2)^2\Big(\frac{\sigma'}{\bar{\sigma}}g^{(m)}_{c_2\sigma'}+\frac{\chi'}{\bar{\chi}}g^{(m)}_{c_2\chi'}\Big),
    \label{eq:g3_general}
\end{multline}
where the universal  functions $g^{(m)}_{\bullet}$ are explicitly defined in integral representations in the supplemental material \cite{SM}. The three groups of terms can be interpreted as follows. The first is the skewness of the initial state. The second describes bulk nonlinearities acting on noise-generated fluctuations. The third describes the same nonlinearities acting on the initial fluctuations. Which terms dominate depends on the initial state, and Eq.~\eqref{eq:g3_general} interpolates between qualitatively different behaviors.

We now discuss how the choice of  the initial state influences the time symmetry of the multi-time correlator~\eqref{eq:scaling}. In particular, we focus on the case with $k=3$ when the scaling function takes the form~\eqref{eq:g3_general}, and compare its symmetry structure with respect to $t_1/t_2$ for both thermal and skewed initial states. First, we observe that, the bulk action is invariant under time reversal due to the Kubo--Martin--Schwinger (KMS) symmetry, whereas the initial vertices generally break it.  For a thermal initial state, the
full action is time-reversal symmetric (including initial vertices) and both $C$ and $G$ propagators are simply functions of relative times. 
The correlator is then stationary and symmetric by reversing the sequence of times $t_i\to t_2-t_i$, with $t_i=\{0,t_1,t_2\}$. This symmetry exchanges the two intervals $\{t_1-0;\,t_2-t_1\}$, and as a result the $g^{(m)}_3(t_1/t_2)$ is symmetric under $t_1\to t_2-t_1$.
By contrast, a skewed initial state explicitly breaks this symmetry, and hence the corresponding $g^{(m)}_3$ is expected to be asymmetric.

\section{Comparison with the effective field theory.}
We now comment on the relation with the Schwinger--Keldysh EFT of
hydrodynamics~\cite{Crossley2017,Glorioso2018}, which leads to the same action from a complementary
starting point based on symmetries. In the EFT, the density
matrix evolves on a forward and a backward branch of the Keldysh contour, each with its own source
$A_s$ and phase $\phi_s$. The conservation laws require the action to
depend only on $B_{s0}=A_{s0}+\partial_t\phi_s$ and $B_{sx}=A_{sx}+\pd\phi_s$~\cite{Glorioso2018}.
With $B_r=(B_1+B_2)/2$ and $B_a=B_1-B_2$, $B_{r0}$ is the local chemical
potential and $\phi_a$ the response field. 
The KMS condition, which combines time
reversal with thermal equilibrium, is the time-reversal symmetry of the MSR action
invoked above. Together with unitarity and the symmetries of a normal
fluid~\cite{Crossley2017,Huang2025}, it fixes at lowest order the Lagrangian of Refs.~\cite{Crossley2017,Delacretaz2024,Gromov2020fracton}
\begin{equation}
    \mathcal L_{\rm EFT}=n(B_{r0})B_{a0}
    +\ii T\sigma(B_{r0})B_{ax}\big(B_{ax}+\tfrac{\ii}{T}\partial_tB_{rx}\big) .
    \label{eq:LEFT}
\end{equation}
The coefficients are functions of $B_{r0}$, the only invariant that carries no
derivative. In this approach, Eq.~\eqref{eq:FH} is usually obtained by taking
the saddle point of the action~\cite{Glorioso2018}. Here, with the sources set
to zero, $B_{a0}=\partial_t\phi_a$, $B_{ax}=\pd\phi_a$, $B_{r0}=\mu$ and
$\partial_tB_{rx}=\pd\mu$, and with $\rt=\ii\phi_a$, we recover the
Lagrangian of Eq.~\eqref{eq:S}.
By expanding $n(\mu)$ and $\sigma(\mu)$ and trading $\mu$
for $n$ we obtain the bulk Lagrangian to cubic order, Eq.~\eqref{eq:L3}, which shows explicitly that the two formulations coincide.

\section{Numerical benchmark.}
We numerically test our predictions in classical one-dimensional spin-$S$ chains whose dynamics conserve the total charge and its first $m$ multipole moments~\cite{Sala2020ergodicity,Khemani2020localization},
\begin{equation}
    Q^{(k)} = \sum_x x^k s^z_x, \quad k=0,1,\dots,m
    \label{eq:spin_charges}
\end{equation}
with $s_x^z\in [-S, ... S-1, S]$ the local spin value at position $x$. The local terms $h^{(m)}_r$ of such Hamiltonians, $H^{(m)}=\sum_r h^{(m)}_r$, raise and lower the spins of $r$ consecutive sites by integers $\ell_i$ such that $\sum_i \ell_i\,i^k=0$ for $k\le m$.
Considering only the shortest possible terms leads to Hilbert space fragmentation~\cite{Sala2020ergodicity,Khemani2020localization}, and an excess density would not relax. To circumvent this effect, we choose the support of the operators and the average density such that the dynamics is ergodic and characterized by subdiffusion with $z=2(m+1)$. In particular, we consider ranges $r=m+2$ and $m+3$; for example for dipole moment conservation, we use $\ell=(-1,2,-1)$ and $(-1,1,1,-1)$~\cite{Feldmeier2020anomalous}.

The conservation laws \eqref{eq:spin_charges} do not rely on quantum coherence and can be implemented by a classical stochastic dynamics that keeps the local moves of $H^{(m)}$ but discards their phases~\cite{Feldmeier2020anomalous}. Each term $h_r^{(m)}(x)$ connects a local configuration $\mathbf s=(s_x,\dots,s_{x+r-1})$ to at most two partners, $h|\mathbf s\rangle$ and $h^\dagger|\mathbf s\rangle$. The automaton replaces the unitary evolution by random swaps between partners, accepted with probability $p\propto |\langle \mathbf{s'} |h+h^\dagger|\mathbf s \rangle |^2 $, in analogy with Fermi's golden rule. Grouping the swaps into two sets and updating non-overlapping segments simultaneously, defines a brick-wall circuit of local stochastic gates in which every move conserves $Q^{(0)}, \dots, Q^{(m)}$.

\begin{figure}[t]
    \centering
        \includegraphics[width=\linewidth]{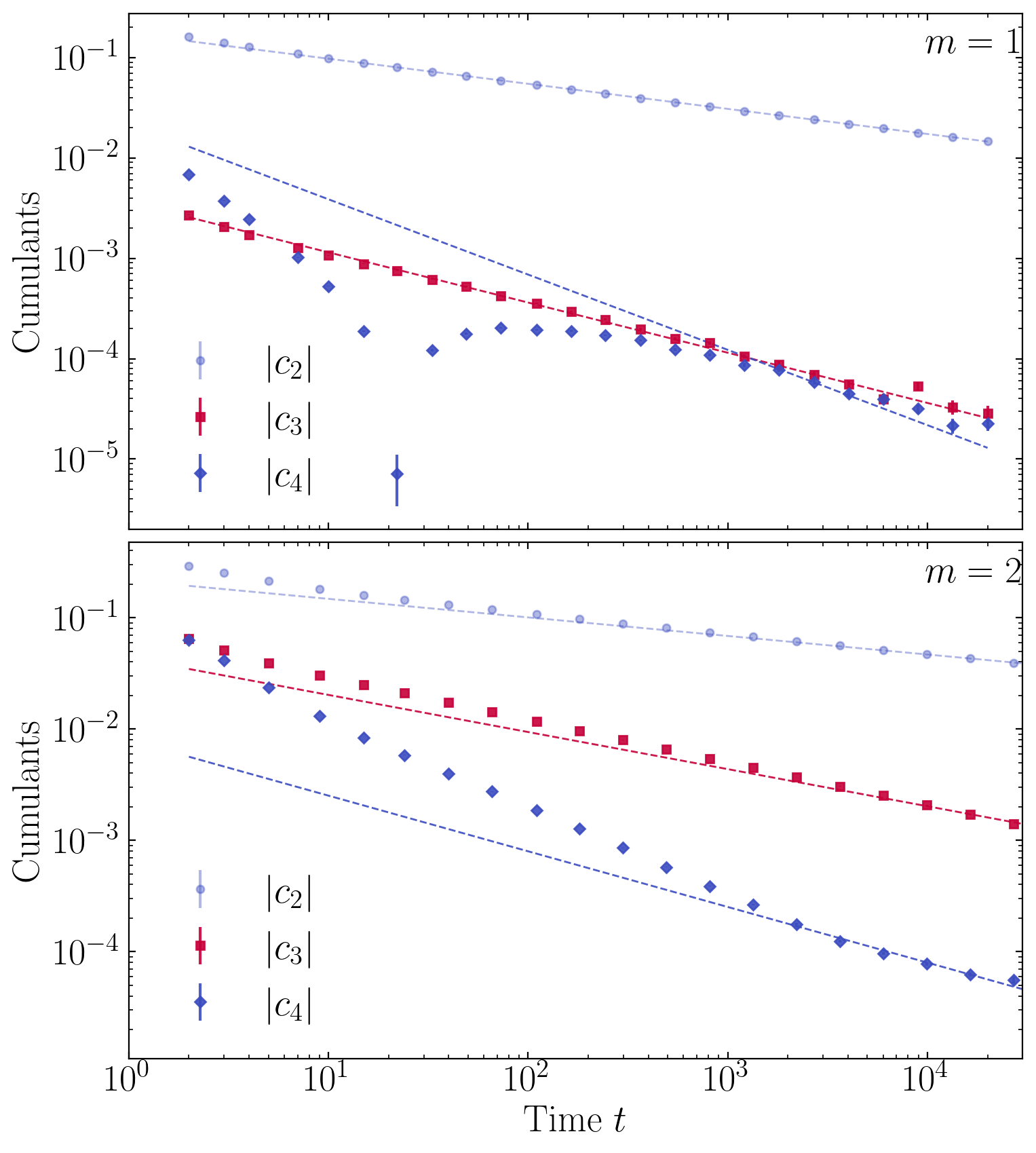}
\vspace{-5mm}
\caption{\textbf{Cumulants.} Universal relaxation of the second, third and fourth cumulants (top) in an $S=2$ dipole-conserving system and (bottom) in a $S=4$ quadrupole-conserving system for $\langle s \rangle=0$ and skewed initial states of $10^5$ sites. The dashed lines indicate the predicted decay of each of the cumulants $c_k(t)\sim t^{-(k-1)/(2(m+1))}$. }
\label{fig:cn_tails}
\end{figure}

We first start from a skewed product state, $P_{0,x}(s) \propto\ee^{\lambda_1s+\lambda_3s^3}$ with $\lambda_3=-0.1$ and $\lambda_1$ fixed by $\bar n = \langle s\rangle=0$, whose initial cumulants $c^0_2$, $c^0_3$ and $c^0_4$ are all nonzero, see supplemental material \cite{SM}. We then compute the time-evolved cumulants $c_k(t)$ of Eq.~\eqref{eq:heart}, averaged over realizations of the automaton, for $k=2,3,4$, see Fig.~\ref{fig:cn_tails}. For both dipole and quadrupole conservation,  at late times the computed cumulants follow the predicted decay $c_k(t)\sim t^{-(k-1)/z}$. 
While the exponents of the cumulants are universal, the amplitudes in general are not. In addition to cumulants $c^0_k$ of the initial state, they involve nonlinear hydrodynamic coefficients, that is, density derivatives of $\sigma$ and $\chi$, which depend on the microscopic dynamics. 
The odd cumulants at $\bar n=0$ are special. There the odd density derivatives of $\sigma$ and $\chi$ vanish by the symmetry $n\to-n$, so that odd cumulants are generated solely by the odd cumulants of the initial state. For $k=3$ the amplitude is then fixed by the initial skewness $c^0_3$ and the diffusivity $\bar D$.  

\begin{figure}[t]
\centering
\includegraphics[width=\linewidth]{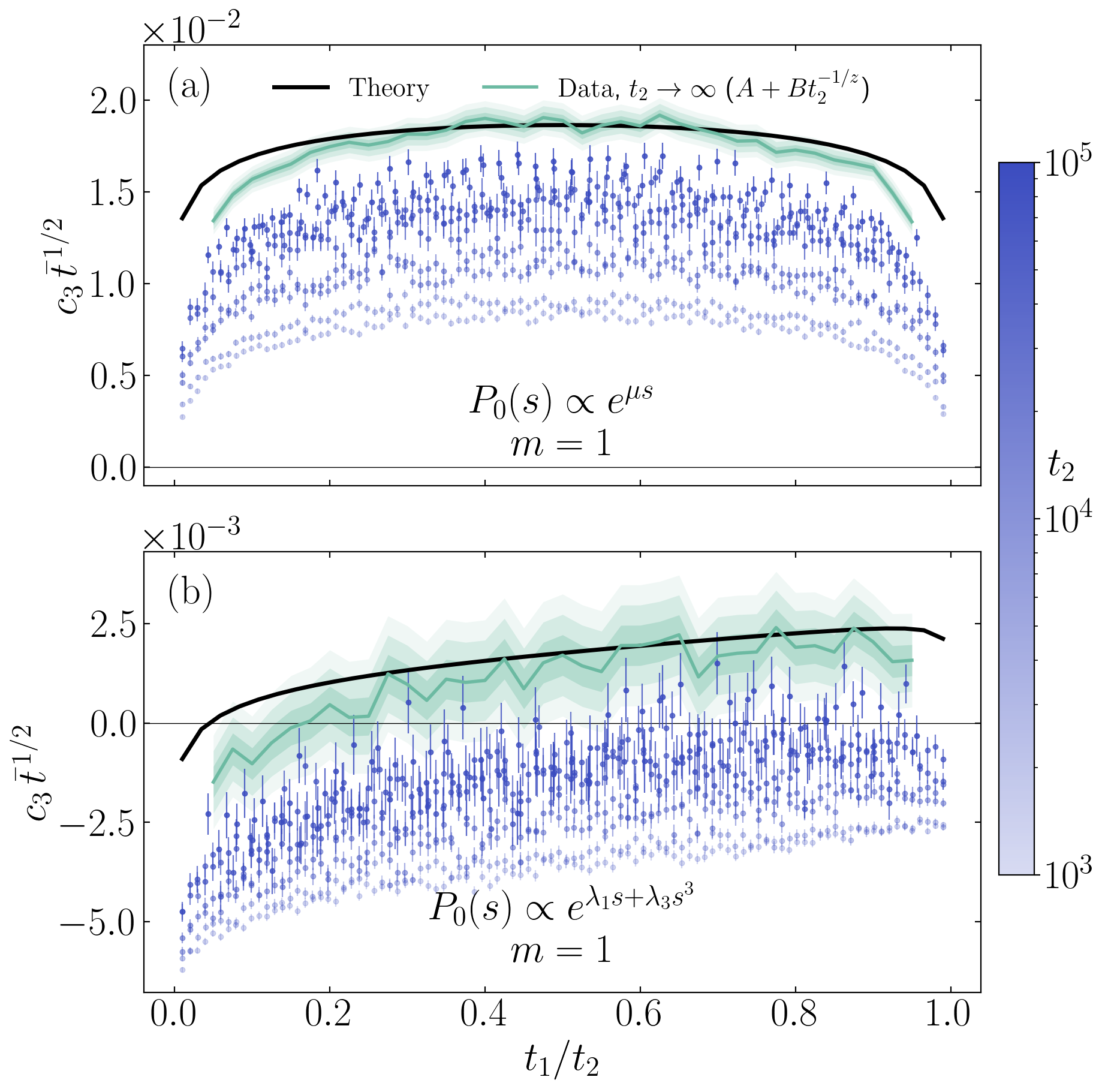}
\caption{
\textbf{Scaling function.} Rescaled three-point function $c_3\,\bar t^{\,2/z}$ for dipole conservation ($m=1$, $2/z=1/2$) as a function of $t_1/t_2$, for different times $t_2$ (colors), starting from product states with $\langle s\rangle=0.05S$. (a) Thermal initial distribution, $P_0(s)\propto\ee^{\mu s}$. (b) Skewed initial distribution, $P_0(s)\propto\ee^{\lambda_1s+\lambda_3s^3}$. Black lines: tree-level prediction, Eq.~\eqref{eq:g3_general}, with all parameters fixed by one- and two-point data. Green lines: extrapolation of the data to $t_2\to\infty$, obtained by fitting $A+B\,t_2^{-1/z}$ at fixed $t_1/t_2$ to data with $t_2\ge10^3$; shaded regions show one, two and three standard deviations.}
\label{fig:g3_m1}
\end{figure}

We now resolve the full time dependence of the three-point function, $\langle s(t_2)s(t_1)s(0)\rangle_c$ with $t_2>t_1>0$ at  $\langle s \rangle=0.05S$, where both the initial and the bulk vertices of Eq.~\eqref{eq:g3_general} contribute. The prediction contains no parameter fitted to three-point data. 
The initial cumulants $c^0_2$ and $c^0_3$ follow from $P_0$, and $T\bar{\chi}$ and $\chi'/\bar{\chi}$ from the thermal distribution at the same density. $\bar{D}$ and $D'/\bar{D}$ are extracted from the two-point functions, Eq.~\eqref{eq:C}, measured at $\langle s\rangle\in\{0,\pm0.1,0.05\}S$ and explicitly taking the derivative. The mobility then follows from $\sigma=D\chi$, $\sigma'/\bar{\sigma}=\chi'/\bar{\chi}+D'/\bar{D}$.
Rescaling the evaluated cumulant $c_3\,\bar t^{\,2/z}$ with the predicted exponent $2/z=1/2$, we find that the data slowly drift with $t_2$ toward the theoretical prediction; see  Fig.~\ref{fig:g3_m1}.
To confirm this, we extrapolate to $t_2\to\infty$ at fixed $t_1/t_2$ with the leading terms, $A+B\,t_2^{-1/z}$, the same form used for the two-point tails. Both initial states behave as predicted above.
For a thermal initial state, in Fig.~\ref{fig:g3_m1}(a), the function is symmetric under $t_1\to t_2-t_1$. 

The theory and extrapolation curves agree within about two standard deviations for $0.2\lesssim t_1/t_2\lesssim0.8$. Closer to the edges, the extrapolation falls visibly below the prediction. There, one of the two time intervals, $t_1$ or $t_2-t_1$, is much shorter than $t_2$, and we expect the leading correction alone to be insufficient.
For a skewed initial state, $P_0(s)\propto\ee^{\lambda_1s+\lambda_3s^3}$  with $\lambda_3=-0.1$ and $\lambda_1$ adjusted such that $\langle s \rangle =  0.05S$, in Fig.~\ref{fig:g3_m1}(b), the function is not symmetric, reflecting the non-stationary initial state. 

The extrapolation follows the shape of the prediction within roughly two standard deviations for $0.15\lesssim t_1/t_2\lesssim0.9$. The same extrapolation is applied to quadrupole conservation in the End Matter. The numerical results are therefore consistent with the theoretical predictions obtained in our work. 

\section{Conclusion and discussion.}
We have shown that universal time-ordered multi-time cumulants of conserved densities can be computed
directly from fluctuating hydrodynamics. Casting the stochastic continuity
equation in MSR form, the nonlinear vertices follow from expanding the mobility
and the chemical potential around the background density, and a generic initial
state enters through vertices at $t=0$. Crucially, beyond ordinary diffusion,
expressing it with the chemical potential is essential in order to define a time-reversal symmetric action. For systems that conserve
the first $m$ multipole moments, tree-level diagrams give the universal decay of
Eq.~\eqref{eq:heart} and the full scaling function of the three-point
correlator, which we confirmed numerically with classically simulable stochastic
automaton circuits with dipole and quadrupole conservation.

Our results generalize beyond the specific model. First, the cumulants of the
initial state enter the scaling functions at the same order as the transport nonlinearities. Hence, as a surprising consequence, the full-counting statistics of the initial state can be measured by computing multi-time correlations.
In addition, the multi-time correlation symmetries define an experimentally and numerically relevant protocol to probe whether the initial state is thermal or not. In fact, we have shown that multi-time cumulants 
yield stationary, time-reversal symmetric correlators for thermal initial states and
generically asymmetric ones for skewed initial states. Furthermore, we have shown that, for
thermal states, the few-point function is controlled by derivatives of the mobility $\sigma$, the only transport coefficient that is not fixed by thermodynamics.

The approach applies to any fluctuating hydrodynamics. 
Hence, a natural next step is to investigate how this picture changes for quantum systems with coupled charge densities. Relevant examples are tilted lattices that conserve charge dipole and energy ~\cite{Burchards2022}, now experimentally accessible with ultracold atom quantum simulators \cite{GuardadoSanchez2020}. Another class is systems that conserve dipole moment and momentum, for which the nonlinearities are relevant below four dimensions and multi-time cumulants could characterize the resulting non-Gaussian fixed point~\cite{Glorioso2022}.

The universal scaling of out-of-time-ordered correlations in systems with conservation laws~\cite{Rakovszky2018,Khemani2018,Feldmeier2021critically} has so far been established
through EFT~\cite{Wang2026,Mishra2025}, and how to capture it within
fluctuating hydrodynamics remains an interesting open question as well.

\section*{Note on related work.---}
During the preparation of this manuscript, we became aware of a study that addresses related questions for diffusive systems~\cite{bernard2026multi}.

\section*{Acknowledgments.}
L.B. thanks Jitendra Kethepalli for inspiring discussions. S.P., A.L.-S. and L.B. acknowledge funding by the Deutsche Forschungsgemeinschaft (DFG, German
Research Foundation) under Projektnummer 277101999 -- TRR 183 (project B01 and
B02), and under Germany's Excellence Strategy -- Cluster of Excellence Matter
and Light for Quantum Computing (ML4Q) EXC 2004/1 -- 390534769.
M.K. acknowledges support from the Deutsche Forschungsgemeinschaft (DFG, German Research Foundation) under Germany’s Excellence Strategy--EXC--2111--390814868, TRR 360 – 492547816 and DFG grants No. KN1254/1-2, KN1254/2-1, the European Union (grant agreement No. 101169765), as well as the Munich Quantum Valley, which is supported by the Bavarian state government with funds from the Hightech Agenda Bayern Plus.

\section*{AI Use Disclosure.}
The authors used the AI tool Claude (Anthropic; Claude Code, model Fable~5.2)
to assist in drafting and revising the text following the authors' annotations and
instructions. The tool Claude Code, model Opus~5.5 was used to debug and optimize the scripts for numerical simulation. The model Opus~5.5 was also used to perform the algebraic steps for the derivation of the universal functions defined in Eq.~\eqref{eq:g3_general} and shown in the Supplemental material. The authors directed this work, verified all the output, and take
full responsibility for the content of the paper.

\bibliography{biblio}

@article{Deutsch1991,
  title = {Quantum statistical mechanics in a closed system},
  volume = {43},
  ISSN = {1094-1622},
  url = {http://dx.doi.org/10.1103/PhysRevA.43.2046},
  DOI = {10.1103/physreva.43.2046},
  number = {4},
  journal = {Physical Review A},
  publisher = {American Physical Society (APS)},
  author = {Deutsch, J. M.},
  year = {1991},
  month = Feb,
  pages = {2046–2049}
}

@misc{bernard2026multi,
      title={Multi-time quantum correlations of a conserved density from macroscopic fluctuation theory}, 
      author={Denis Bernard and Laura Foini},
      year={2026},
      eprint={2612.26834},
      archivePrefix={arXiv},
      primaryClass={cond-mat.stat-mech},
      url={https://arxiv.org/abs/2612.26834}, 
}

@article{Srednicki1994,
  title = {Chaos and quantum thermalization},
  volume = {50},
  ISSN = {1095-3787},
  url = {http://dx.doi.org/10.1103/PhysRevE.50.888},
  DOI = {10.1103/physreve.50.888},
  number = {2},
  journal = {Physical Review E},
  publisher = {American Physical Society (APS)},
  author = {Srednicki, Mark},
  year = {1994},
  month = Aug,
  pages = {888–901}
}

@article{Rigol2008,
  title = {Thermalization and its mechanism for generic isolated quantum systems},
  volume = {452},
  ISSN = {1476-4687},
  url = {http://dx.doi.org/10.1038/nature06838},
  DOI = {10.1038/nature06838},
  number = {7189},
  journal = {Nature},
  publisher = {Springer Science and Business Media LLC},
  author = {Rigol, Marcos and Dunjko, Vanja and Olshanii, Maxim},
  year = {2008},
  month = Apr,
  pages = {854–858}
}

@article{DAlessio2016,
  title = {From quantum chaos and eigenstate thermalization to statistical mechanics and thermodynamics},
  volume = {65},
  ISSN = {1460-6976},
  url = {http://dx.doi.org/10.1080/00018732.2016.1198134},
  DOI = {10.1080/00018732.2016.1198134},
  number = {3},
  journal = {Advances in Physics},
  publisher = {Informa UK Limited},
  author = {D’Alessio, Luca and Kafri, Yariv and Polkovnikov, Anatoli and Rigol, Marcos},
  year = {2016},
  month = May,
  pages = {239–362}
}

@article{Polkovnikov2011,
  title = {<i>Colloquium</i>: Nonequilibrium dynamics of closed interacting quantum systems},
  volume = {83},
  ISSN = {1539-0756},
  url = {http://dx.doi.org/10.1103/RevModPhys.83.863},
  DOI = {10.1103/revmodphys.83.863},
  number = {3},
  journal = {Reviews of Modern Physics},
  publisher = {American Physical Society (APS)},
  author = {Polkovnikov, Anatoli and Sengupta, Krishnendu and Silva, Alessandro and Vengalattore, Mukund},
  year = {2011},
  month = Aug,
  pages = {863–883}
}

@article{Kadanoff1963,
  title = {Hydrodynamic equations and correlation functions},
  volume = {24},
  ISSN = {0003-4916},
  url = {http://dx.doi.org/10.1016/0003-4916(63)90078-2},
  DOI = {10.1016/0003-4916(63)90078-2},
  journal = {Annals of Physics},
  publisher = {Elsevier BV},
  author = {Kadanoff, Leo P and Martin, Paul C},
  year = {1963},
  month = Oct,
  pages = {419–469}
}

@PROCEEDINGS{Forster1975,
        title = "{Hydrodynamic fluctuations, broken symmetry, and correlation functions}",
    booktitle = {Reading},
         year = 1975,
       editor = {{Forster}, D.},
       volume = {47},
        month = jan,
       adsurl = {https://ui.adsabs.harvard.edu/abs/1975wbi....47.....F}
}

@BOOK{Landau1959,
       author = {{Landau}, Lev Davidovich and {Lifshitz}, E.~M.},
        title = "{Fluid mechanics}",
         year = 1959,
       adsurl = {https://ui.adsabs.harvard.edu/abs/1959flme.book.....L}
}

@article{Kovtun2012,
  title = {Lectures on hydrodynamic fluctuations in relativistic theories},
  volume = {45},
  ISSN = {1751-8121},
  url = {http://dx.doi.org/10.1088/1751-8113/45/47/473001},
  DOI = {10.1088/1751-8113/45/47/473001},
  number = {47},
  journal = {Journal of Physics A: Mathematical and Theoretical},
  publisher = {IOP Publishing},
  author = {Kovtun, Pavel},
  year = {2012},
  month = Nov,
  pages = {473001}
}

@article{Bertini2021,
  title = {Finite-temperature transport in one-dimensional quantum lattice models},
  author = {Bertini, B. and Heidrich-Meisner, F. and Karrasch, C. and Prosen, T. and Steinigeweg, R. and {\ifmmode \check{Z}\else \v{Z}\fi{}}nidari{\ifmmode \check{c}\else \v{c}\fi{}}, M.},
  journal = {Rev. Mod. Phys.},
  volume = {93},
  issue = {2},
  pages = {025003},
  numpages = {71},
  year = {2021},
  month = {May},
  publisher = {American Physical Society},
  doi = {10.1103/RevModPhys.93.025003},
  url = {https://link.aps.org/doi/10.1103/RevModPhys.93.025003}
}

@article{Lucas2018,
  title = {Hydrodynamics of electrons in graphene},
  volume = {30},
  ISSN = {1361-648X},
  url = {http://dx.doi.org/10.1088/1361-648X/aaa274},
  DOI = {10.1088/1361-648x/aaa274},
  number = {5},
  journal = {Journal of Physics: Condensed Matter},
  publisher = {IOP Publishing},
  author = {Lucas, Andrew and Fong, Kin Chung},
  year = {2018},
  month = Jan,
  pages = {053001}
}

@article{Bertini2015,
  title = {Macroscopic fluctuation theory},
  volume = {87},
  ISSN = {1539-0756},
  url = {http://dx.doi.org/10.1103/RevModPhys.87.593},
  DOI = {10.1103/revmodphys.87.593},
  number = {2},
  journal = {Reviews of Modern Physics},
  publisher = {American Physical Society (APS)},
  author = {Bertini, Lorenzo and De Sole, Alberto and Gabrielli, Davide and Jona-Lasinio, Giovanni and Landim, Claudio},
  year = {2015},
  month = {June},
  pages = {593–636}
}

@article{Rosenberg2024,
  title = {Dynamics of magnetization at infinite temperature in a Heisenberg spin chain},
  volume = {384},
  ISSN = {1095-9203},
  url = {http://dx.doi.org/10.1126/science.adi7877},
  DOI = {10.1126/science.adi7877},
  number = {6691},
  journal = {Science},
  publisher = {American Association for the Advancement of Science (AAAS)},
  author = {Rosenberg, E. and others},
  year = {2024},
  month = Apr,
  pages = {48–53}
}

@article{Wienand2024,
  title = {Emergence of fluctuating hydrodynamics in chaotic quantum systems},
  volume = {20},
  ISSN = {1745-2481},
  url = {http://dx.doi.org/10.1038/s41567-024-02611-z},
  DOI = {10.1038/s41567-024-02611-z},
  number = {11},
  journal = {Nature Physics},
  publisher = {Springer Science and Business Media LLC},
  author = {Wienand, Julian F. and Karch, Simon and Impertro, Alexander and Schweizer, Christian and McCulloch, Ewan and Vasseur, Romain and Gopalakrishnan, Sarang and Aidelsburger, Monika and Bloch, Immanuel},
  year = {2024},
  month = Aug,
  pages = {1732–1737}
}

@Article{Maldacena2016,
author={Maldacena, Juan
and Shenker, Stephen H.
and Stanford, Douglas},
title={A bound on chaos},
journal={Journal of High Energy Physics},
year={2016},
month={Aug},
day={17},
volume={2016},
number={8},
pages={106},
issn={1029-8479},
doi={10.1007/JHEP08(2016)106},
url={https://doi.org/10.1007/JHEP08(2016)106}
}

@Article{Hosur2016,
author={Hosur, Pavan
and Qi, Xiao-Liang
and Roberts, Daniel A.
and Yoshida, Beni},
title={Chaos in quantum channels},
journal={Journal of High Energy Physics},
year={2016},
month={Feb},
day={01},
volume={2016},
number={2},
pages={4},
issn={1029-8479},
doi={10.1007/JHEP02(2016)004},
url={https://doi.org/10.1007/JHEP02(2016)004}
}

@misc{Mishra2025,
  title = {Theory of Out-of-Time-Ordered Transport},
  author = {Mishra, Ruchira and Wang, Jiaozi and Pappalardi, Silvia and Delacr{\'e}taz, Luca V.},
  journal = {Phys. Rev. X},
  volume = {16},
  issue = {4},
  pages = {041010},
  numpages = {24},
  year = {2026},
  month = {Oct},
  publisher = {American Physical Society},
  doi = {10.1103/b5vq-s853},
  url = {https://link.aps.org/doi/10.1103/b5vq-s853}
}

@Article{Crossley2017,
author={Crossley, Michael
and Glorioso, Paolo
and Liu, Hong},
title={Effective field theory of dissipative fluids},
journal={Journal of High Energy Physics},
year={2017},
month={Sep},
day={20},
volume={2017},
number={9},
pages={95},
issn={1029-8479},
doi={10.1007/JHEP09(2017)095},
url={https://doi.org/10.1007/JHEP09(2017)095}
}

@misc{Glorioso2018,
  doi = {10.48550/ARXIV.1805.09331},
  url = {https://arxiv.org/abs/1805.09331},
  author = {Glorioso, Paolo and Liu, Hong},
  title = {Lectures on non-equilibrium effective field theories and fluctuating hydrodynamics},
  publisher = {arXiv},
  year = {2018},
  copyright = {arXiv.org perpetual, non-exclusive license}
}

@article{Foini2019,
  title = {Eigenstate thermalization hypothesis and out of time order correlators},
  author = {Foini, Laura and Kurchan, Jorge},
  journal = {Phys. Rev. E},
  volume = {99},
  issue = {4},
  pages = {042139},
  numpages = {12},
  year = {2019},
  month = {Apr},
  publisher = {American Physical Society},
  doi = {10.1103/PhysRevE.99.042139},
  url = {https://link.aps.org/doi/10.1103/PhysRevE.99.042139}
}

@article{Pappalardi2022,
  title = {Eigenstate Thermalization Hypothesis and Free Probability},
  author = {Pappalardi, Silvia and Foini, Laura and Kurchan, Jorge},
  journal = {Phys. Rev. Lett.},
  volume = {129},
  issue = {17},
  pages = {170603},
  numpages = {6},
  year = {2022},
  month = {Oct},
  publisher = {American Physical Society},
  doi = {10.1103/PhysRevLett.129.170603},
  url = {https://link.aps.org/doi/10.1103/PhysRevLett.129.170603}
}

@article{Wang2026,
  title = {Eigenstate Thermalization Hypothesis Correlations via Nonlinear Hydrodynamics},
  author = {Wang, Jiaozi and Mishra, Ruchira and Yang, Tian-Hua and Delacr{\'e}taz, Luca V. and Pappalardi, Silvia},
  journal = {Phys. Rev. Lett.},
  volume = {136},
  issue = {13},
  pages = {130402},
  numpages = {10},
  year = {2026},
  month = {Mar},
  publisher = {American Physical Society},
  doi = {10.1103/prv4-948b},
  url = {https://link.aps.org/doi/10.1103/prv4-948b}
}

@article{Delacretaz2024,
	title = {Nonlinear response in diffusive systems},
	pages = {047},
	author = {Delacrétaz, Luca V. and Mishra, Ruchira},
	journal = {SciPost Phys.},
	volume = {16},
	year = {2024},
	publisher = {SciPost},
	doi = {10.21468/SciPostPhys.16.2.047},
	url = {https://scipost.org/10.21468/SciPostPhys.16.2.047}
}

@article{MSR1973,
  title = {Statistical Dynamics of Classical Systems},
  volume = {8},
  ISSN = {0556-2791},
  url = {http://dx.doi.org/10.1103/PhysRevA.8.423},
  DOI = {10.1103/physreva.8.423},
  number = {1},
  journal = {Physical Review A},
  publisher = {American Physical Society (APS)},
  author = {Martin, P. C. and Siggia, E. D. and Rose, H. A.},
  year = {1973},
  month = {July},
  pages = {423–437}
}

@article{Janssen1976,
  title = {On a Lagrangean for classical field dynamics and renormalization group calculations of dynamical critical properties},
  volume = {23},
  ISSN = {1434-6036},
  url = {http://dx.doi.org/10.1007/BF01316547},
  DOI = {10.1007/bf01316547},
  number = {4},
  journal = {Zeitschrift für Physik B Condensed Matter and Quanta},
  publisher = {Springer Science and Business Media LLC},
  author = {Janssen, Hans-Karl},
  year = {1976},
  month = {Dec},
  pages = {377–380}
}

@misc{DeDominicis1976,
title = {Technics of field renormalization and dynamics of critical phenomena},
author = {de Dominicis, C},
abstractNote = {The dynamics of critical phenomena as is described by stochastic equations of the Landau-Ginzburg type with or without conservation law, is studied by the technique of field renormalization. The case of mode coupling systems is briefly touched upon.},
journal = [],
volume = {1},
place = {France},
year = {1976},
month = {Jan}
}

@article{Feldmeier2020anomalous,
   author = {Johannes Feldmeier and Pablo Sala and Giuseppe de Tomasi and Frank Pollmann and Michael Knap},
   doi = {10.1103/PhysRevLett.125.245303},
   issn = {0031-9007},
   issue = {24},
   journal = {Physical Review Letters},
   month = {12},
   pages = {245303},
   pmid = {33412070},
   publisher = {American Physical Society},
   title = {Anomalous Diffusion in Dipole- and Higher-Moment Conserving Systems},
   volume = {125},
   url = {http://arxiv.org/abs/2004.00635 http://dx.doi.org/10.1103/PhysRevLett.125.245303},
   year = {2020}
}

@article{Guo2022fracton,
   author = {Jinkang Guo and Paolo Glorioso and Andrew Lucas},
   doi = {10.1103/PhysRevLett.129.150603},
   issn = {0031-9007},
   issue = {15},
   journal = {Physical Review Letters},
   month = {10},
   pages = {150603},
   pmid = {36269947},
   publisher = {American Physical Society},
   title = {Fracton Hydrodynamics without Time-Reversal Symmetry},
   volume = {129},
   url = {https://link.aps.org/doi/10.1103/PhysRevLett.129.150603},
   year = {2022}
}

@Article{Chao2021,
author={Chao, Jingyi
and Sch{\"a}fer, Thomas},
title={Multiplicative noise and the diffusion of conserved densities},
journal={Journal of High Energy Physics},
year={2021},
month={Jan},
day={13},
volume={2021},
number={1},
pages={71},
issn={1029-8479},
doi={10.1007/JHEP01(2021)071},
url={https://doi.org/10.1007/JHEP01(2021)071}
}

@article{Gromov2020fracton,
  title = {Fracton hydrodynamics},
  author = {Gromov, Andrey and Lucas, Andrew and Nandkishore, Rahul M.},
  journal = {Phys. Rev. Res.},
  volume = {2},
  issue = {3},
  pages = {033124},
  numpages = {11},
  year = {2020},
  month = {Jul},
  publisher = {American Physical Society},
  doi = {10.1103/PhysRevResearch.2.033124},
  url = {https://link.aps.org/doi/10.1103/PhysRevResearch.2.033124}
}

@article{Glorioso2022,
  title = {Breakdown of hydrodynamics below four dimensions in a fracton fluid},
  volume = {18},
  ISSN = {1745-2481},
  url = {http://dx.doi.org/10.1038/s41567-022-01631-x},
  DOI = {10.1038/s41567-022-01631-x},
  number = {8},
  journal = {Nature Physics},
  publisher = {Springer Science and Business Media LLC},
  author = {Glorioso, Paolo and Guo, Jinkang and Rodriguez-Nieva, Joaquin F. and Lucas, Andrew},
  year = {2022},
  month = {June},
  pages = {912–917}
}

@article{GuardadoSanchez2020,
  title = {Subdiffusion and Heat Transport in a Tilted Two-Dimensional Fermi-Hubbard System},
  author = {Guardado-Sanchez, Elmer and Morningstar, Alan and Spar, Benjamin M. and Brown, Peter T. and Huse, David A. and Bakr, Waseem S.},
  journal = {Phys. Rev. X},
  volume = {10},
  issue = {1},
  pages = {011042},
  numpages = {8},
  year = {2020},
  month = {Feb},
  publisher = {American Physical Society},
  doi = {10.1103/PhysRevX.10.011042},
  url = {https://link.aps.org/doi/10.1103/PhysRevX.10.011042}
}

@article{Iaconis2021,
  title = {Multipole conservation laws and subdiffusion in any dimension},
  author = {Iaconis, Jason and Lucas, Andrew and Nandkishore, Rahul},
  journal = {Phys. Rev. E},
  volume = {103},
  issue = {2},
  pages = {022142},
  numpages = {7},
  year = {2021},
  month = {Feb},
  publisher = {American Physical Society},
  doi = {10.1103/PhysRevE.103.022142},
  url = {https://link.aps.org/doi/10.1103/PhysRevE.103.022142}
}

@article{Burchards2022,
  title = {Coupled hydrodynamics in dipole-conserving quantum systems},
  author = {Burchards, Ansgar G. and Feldmeier, Johannes and Schuckert, Alexander and Knap, Michael},
  journal = {Phys. Rev. B},
  volume = {105},
  issue = {20},
  pages = {205127},
  numpages = {14},
  year = {2022},
  month = {May},
  publisher = {American Physical Society},
  doi = {10.1103/PhysRevB.105.205127},
  url = {https://link.aps.org/doi/10.1103/PhysRevB.105.205127}
}

@article{Han2024scaling,
  title = {Scaling and Localization in Multipole-Conserving Diffusion},
  author = {Han, Jung Hoon and Lake, Ethan and Ro, Sunghan},
  journal = {Phys. Rev. Lett.},
  volume = {132},
  issue = {13},
  pages = {137102},
  numpages = {6},
  year = {2024},
  month = {Mar},
  publisher = {American Physical Society},
  doi = {10.1103/PhysRevLett.132.137102},
  url = {https://link.aps.org/doi/10.1103/PhysRevLett.132.137102}
}

@article{Hart2022hidden,
  title = {Hidden quasiconservation laws in fracton hydrodynamics},
  author = {Hart, Oliver and Lucas, Andrew and Nandkishore, Rahul},
  journal = {Phys. Rev. E},
  volume = {105},
  issue = {4},
  pages = {044103},
  numpages = {14},
  year = {2022},
  month = {Apr},
  publisher = {American Physical Society},
  doi = {10.1103/PhysRevE.105.044103},
  url = {https://link.aps.org/doi/10.1103/PhysRevE.105.044103}
}

@article{Meerson2024relaxation,
  title = {Relaxation and fluctuations of a mass- and dipole-conserving stochastic lattice gas},
  author = {Meerson, Baruch},
  journal = {Phys. Rev. Res.},
  volume = {6},
  issue = {3},
  pages = {033242},
  numpages = {9},
  year = {2024},
  month = {Sep},
  publisher = {American Physical Society},
  doi = {10.1103/PhysRevResearch.6.033242},
  url = {https://link.aps.org/doi/10.1103/PhysRevResearch.6.033242}
}

@article{Sala2020ergodicity,
   author = {Pablo Sala and Tibor Rakovszky and Ruben Verresen and Michael Knap and Frank Pollmann},
   doi = {10.1103/PhysRevX.10.011047},
   issn = {2160-3308},
   issue = {1},
   journal = {Physical Review X},
   month = {2},
   pages = {011047},
   publisher = {American Physical Society},
   title = {Ergodicity Breaking Arising from Hilbert Space Fragmentation in Dipole-Conserving Hamiltonians},
   volume = {10},
   url = {https://link.aps.org/doi/10.1103/PhysRevX.10.011047},
   year = {2020}
}

@article{Khemani2020localization,
   author = {Vedika Khemani and Michael Hermele and Rahul Nandkishore},
   doi = {10.1103/PhysRevB.101.174204},
   issn = {2469-9950},
   issue = {17},
   journal = {Physical Review B},
   month = {5},
   pages = {174204},
   publisher = {American Physical Society},
   title = {Localization from Hilbert space shattering: From theory to physical realizations},
   volume = {101},
   url = {https://link.aps.org/doi/10.1103/PhysRevB.101.174204},
   year = {2020}
}

@article{Hertz2017path,
   author = {John A Hertz and Yasser Roudi and Peter Sollich},
   doi = {10.1088/1751-8121/50/3/033001},
   issn = {1751-8113},
   issue = {3},
   journal = {Journal of Physics A: Mathematical and Theoretical},
   month = {1},
   pages = {033001},
   title = {Path integral methods for the dynamics of stochastic and disordered systems},
   volume = {50},
   url = {https://iopscience.iop.org/article/10.1088/1751-8121/50/3/033001},
   year = {2017}
}

@article{Huang2025,
  title = {Hydrodynamics as the effective field theory of strong-to-weak spontaneous symmetry breaking},
  author = {Huang, Xiaoyang and Qi, Marvin and Zhang, Jian-Hao and Lucas, Andrew},
  journal = {Phys. Rev. B},
  volume = {111},
  issue = {12},
  pages = {125147},
  numpages = {10},
  year = {2025},
  month = {Mar},
  publisher = {American Physical Society},
  doi = {10.1103/PhysRevB.111.125147},
  url = {https://link.aps.org/doi/10.1103/PhysRevB.111.125147}
}

@article{SM,
	Journal = {See Supplemental Material }
}

@article{Brown2019,
  title = {Bad metallic transport in a cold atom Fermi-Hubbard system},
  volume = {363},
  ISSN = {1095-9203},
  url = {http://dx.doi.org/10.1126/science.aat4134},
  DOI = {10.1126/science.aat4134},
  number = {6425},
  journal = {Science},
  publisher = {American Association for the Advancement of Science (AAAS)},
  author = {Brown, Peter T. and Mitra, Debayan and Guardado-Sanchez, Elmer and Nourafkan, Reza and Reymbaut, Alexis and Hébert, Charles-David and Bergeron, Simon and Tremblay, A.-M. S. and Kokalj, Jure and Huse, David A. and Schauß, Peter and Bakr, Waseem S.},
  year = {2019},
  month = Jan,
  pages = {379–382}
}

@article{Nichols2019,
  title = {Spin transport in a Mott insulator of ultracold fermions},
  volume = {363},
  ISSN = {1095-9203},
  url = {http://dx.doi.org/10.1126/science.aat4387},
  DOI = {10.1126/science.aat4387},
  number = {6425},
  journal = {Science},
  publisher = {American Association for the Advancement of Science (AAAS)},
  author = {Nichols, Matthew A. and Cheuk, Lawrence W. and Okan, Melih and Hartke, Thomas R. and Mendez, Enrique and Senthil, T. and Khatami, Ehsan and Zhang, Hao and Zwierlein, Martin W.},
  year = {2019},
  month = Jan,
  pages = {383–387}
}

@article{Joshi2022,
  title = {Observing emergent hydrodynamics in a long-range quantum magnet},
  volume = {376},
  ISSN = {1095-9203},
  url = {http://dx.doi.org/10.1126/science.abk2400},
  DOI = {10.1126/science.abk2400},
  number = {6594},
  journal = {Science},
  publisher = {American Association for the Advancement of Science (AAAS)},
  author = {Joshi, M. K. and Kranzl, F. and Schuckert, A. and Lovas, I. and Maier, C. and Blatt, R. and Knap, M. and Roos, C. F.},
  year = {2022},
  month = May,
  pages = {720–724}
}

@article{Wei2022,
  title = {Quantum gas microscopy of Kardar-Parisi-Zhang superdiffusion},
  volume = {376},
  ISSN = {1095-9203},
  url = {http://dx.doi.org/10.1126/science.abk2397},
  DOI = {10.1126/science.abk2397},
  number = {6594},
  journal = {Science},
  publisher = {American Association for the Advancement of Science (AAAS)},
  author = {Wei, David and Rubio-Abadal, Antonio and Ye, Bingtian and Machado, Francisco and Kemp, Jack and Srakaew, Kritsana and Hollerith, Simon and Rui, Jun and Gopalakrishnan, Sarang and Yao, Norman Y. and Bloch, Immanuel and Zeiher, Johannes},
  year = {2022},
  month = May,
  pages = {716–720}
}

@article{Lu2017,
  title = {Coherent Two-Dimensional Terahertz Magnetic Resonance Spectroscopy of Collective Spin Waves},
  author = {Lu, Jian and Li, Xian and Hwang, Harold Y. and Ofori-Okai, Benjamin K. and Kurihara, Takayuki and Suemoto, Tohru and Nelson, Keith A.},
  journal = {Phys. Rev. Lett.},
  volume = {118},
  issue = {20},
  pages = {207204},
  numpages = {6},
  year = {2017},
  month = {May},
  publisher = {American Physical Society},
  doi = {10.1103/PhysRevLett.118.207204},
  url = {https://link.aps.org/doi/10.1103/PhysRevLett.118.207204}
}

@article{Orenstein2012,
  title = {Ultrafast spectroscopy of quantum materials},
  volume = {65},
  ISSN = {1945-0699},
  url = {http://dx.doi.org/10.1063/PT.3.1717},
  DOI = {10.1063/pt.3.1717},
  number = {9},
  journal = {Physics Today},
  publisher = {AIP Publishing},
  author = {Orenstein, Joseph},
  year = {2012},
  month = Aug,
  pages = {44–50}
}

@article{Woerner2013,
  title = {Ultrafast two-dimensional terahertz spectroscopy of elementary excitations in solids},
  volume = {15},
  ISSN = {1367-2630},
  url = {http://dx.doi.org/10.1088/1367-2630/15/2/025039},
  DOI = {10.1088/1367-2630/15/2/025039},
  number = {2},
  journal = {New Journal of Physics},
  publisher = {IOP Publishing},
  author = {Woerner, Michael and Kuehn, Wilhelm and Bowlan, Pamela and Reimann, Klaus and Elsaesser, Thomas},
  year = {2013},
  month = Feb,
  pages = {025039}
}

@misc{Kitaev2015,
  author       = {Kitaev, A. Y.},
  title        = {A simple model of quantum holography},
  howpublished = {Talks at the KITP Program on Entanglement in Strongly-Correlated Quantum Matter, University of California, Santa Barbara},
  year         = {2015},
  note         = {\url{https://online.kitp.ucsb.edu/online/entangled15/}}
}

@article{Mahmood2021,
  author  = {Mahmood, Fahad and Chaudhuri, Dipanjan and Gopalakrishnan, Sarang and Nandkishore, Rahul and Armitage, N. P.},
  title   = {Observation of a marginal {F}ermi glass},
  journal = {Nature Physics},
  volume  = {17},
  pages   = {627},
  year    = {2021},
  doi     = {10.1038/s41567-020-01149-0}
}

@article{Zhang2024,
  author  = {Zhang, Zhuquan and Gao, Frank Y. and Curtis, Jonathan B. and Liu, Zi-Jie and Chien, Yu-Che and von Hoegen, Alexander and Wong, Man Tou and Kurihara, Takayuki and Suemoto, Tohru and Narang, Prineha and Baldini, Edoardo and Nelson, Keith A.},
  title   = {Terahertz field-induced nonlinear coupling of two magnon modes in an antiferromagnet},
  journal = {Nature Physics},
  volume  = {20},
  pages   = {801--806},
  year    = {2024},
  doi     = {10.1038/s41567-024-02386-3}
}

@article{Eyink1996,
  author  = {Eyink, Gregory L. and Lebowitz, Joel L. and Spohn, Herbert},
  title   = {Hydrodynamics and fluctuations outside of local equilibrium: Driven diffusive systems},
  journal = {Journal of Statistical Physics},
  volume  = {83},
  number  = {3-4},
  pages   = {385--472},
  year    = {1996},
  doi     = {10.1007/BF02183738}
}

@article{Zerba2025,
  author  = {Zerba, Caterina and Seidel, Alexander and Pollmann, Frank and Knap, Michael},
  title   = {Emergent Fracton Hydrodynamics in the Fractional Quantum {H}all Regime of Ultracold Atoms},
  journal = {PRX Quantum},
  volume  = {6},
  pages   = {020321},
  year    = {2025},
  doi     = {10.1103/PRXQuantum.6.020321}
}

@article{Rakovszky2018,
  author  = {Rakovszky, Tibor and Pollmann, Frank and von Keyserlingk, C. W.},
  title   = {Diffusive Hydrodynamics of Out-of-Time-Ordered Correlators with Charge Conservation},
  journal = {Physical Review X},
  volume  = {8},
  pages   = {031058},
  year    = {2018},
  doi     = {10.1103/PhysRevX.8.031058}
}

@article{Khemani2018,
  author  = {Khemani, Vedika and Vishwanath, Ashvin and Huse, David A.},
  title   = {Operator Spreading and the Emergence of Dissipative Hydrodynamics under Unitary Evolution with Conservation Laws},
  journal = {Physical Review X},
  volume  = {8},
  pages   = {031057},
  year    = {2018},
  doi     = {10.1103/PhysRevX.8.031057}
}

@article{Feldmeier2021critically,
  author  = {Feldmeier, Johannes and Knap, Michael},
  title   = {Critically Slow Operator Dynamics in Constrained Many-Body Systems},
  journal = {Phys. Rev. Lett.},
  volume  = {127},
  pages   = {235301},
  year    = {2021},
  doi     = {10.1103/PhysRevLett.127.235301}
}
\bibliographystyle{apsrev4-2}

\newpage
\begin{center}
{\large End Matter - Universal multi-time correlations in non-conventional fluctuating hydrodynamics
}
\end{center}

\section{Equilibrium values of cumulants.}
In this section we show the equilibrium values of the second and third cumulants in the thermal state, for a generic model with conserved charge $Q=\int\dd x\,(\bar n+n)$.
At equilibrium the system is described by the grand-canonical distribution $\propto\ee^{-(H-\mu Q)/T}$, with partition function $Z(\mu)=\mathrm{Tr}\,\ee^{-(H-\mu Q)/T}$. Since $\mu$ enters only through $\mu Q/T$, each derivative $T\partial_\mu$ brings down one power of $Q$, and the cumulants of $Q$ per unit volume are
\begin{equation}
    c^0_j=\frac{T^{\,j}}{V}\,\partial^{\,j}_\mu\ln Z ,\qquad\text{so that}\qquad c^0_{j+1}=T\,\partial_\mu c^0_j ,
\end{equation}
with $\bar n=c^0_1$. The susceptibility $\chi=\partial\bar n/\partial\mu$ is given by $c^0_2 = T\chi$. Higher cumulants are obtained by $\mu$-derivatives. Hence, with $\chi'=\partial\chi/\partial\bar n$, we find
\begin{equation}
    c^0_2 = T\bar{\chi} = \frac{T\bar{\sigma}}{\bar{D}},
\end{equation}
\begin{equation}
    c^0_3 = T\,\frac{dc^0_2}{d\mu} =T^2\,\frac{d\bar n}{d\mu}\frac{d\chi}{d\bar n}=T^2\bar{\chi}\,\chi'=(c^0_2)^2\,\frac{\chi'}{\bar{\chi}}.
\end{equation}

\section{Computation of the Gaussian propagators.}
In this section we show the derivation of Gaussian propagators from the quadratic part of the MSR action, written in Fourier space 
\begin{equation}
\begin{split}
S_2&=\int\frac{\dd k}{2\pi}\Big\{\int_{0^-}^{\infty}\!\dd t\Big[{\rt}_{-k}(t)\,(\partial_t+\bar{D}k^{2(m+1)})\,n_k(t)-\\&-T\bar{\sigma}k^{2(m+1)}\,{\rt}_{-k}(t){\rt}_k(t)\Big]-\frac{c^0_2}{2}\,{\rt}_{-k}(0^-){\rt}_k(0^-)\Big\}.
\end{split}
\label{eq:S2k}
\end{equation}
In order to compute the propagator, we use the Schwinger-Dyson formula for the ensemble average of a functional $f=f[\phi]$ with $\phi$ either $n$ or $\rt$
\begin{equation}
0=\int\!\mathcal D n\,\mathcal D{\rt}\;\frac{\delta}{\delta\phi}\Big(f\,e^{-S_2}\Big)
\Longrightarrow
\Big\langle\frac{\delta f}{\delta\phi}\Big\rangle=\Big\langle f\,\frac{\delta S_2}{\delta\phi}\Big\rangle .
\label{eq:SD}
\end{equation}
Hence, considering $\phi$ be either $n$ or ${\rt}$ we compute the two variations of the Gaussian action
\begin{align}
\label{eq:dSdrt}
\frac{\delta S_2}{\delta{\rt}_{-k}(t)}&=(\partial_t+\bar{D}k^{2(m+1)})n_k(t)-\\&\nonumber-2T\bar{\sigma}k^{2(m+1)}\,{\rt}_k(t)\,\theta(t)-c^0_2\,\delta(t-0^-)\,{\rt}_k(0^-),\\
\frac{\delta S_2}{\delta n_{k}(t)}&=(-\partial_t+\bar{D}k^{2(m+1)})\,{\rt}_{-k}(t).\label{eq:dSdr}
\end{align}

\subsection{Correlator $\langle{\rt}{\rt}\rangle$}
By setting $f={\rt}_k$ and $\phi=n_k$ we find
\begin{equation}
    (\partial_t+\bar{D}k^{2(m+1)})\,\langle{\rt}_{k}(t){\rt}_{k}(t')\rangle=\Big\langle\frac{\delta{\rt}}{\delta n}\Big\rangle=0
\end{equation}
for which the unique solution consistent with a zero initial condition is $\langle{\rt}_{k}(t){\rt}_{k}(t')\rangle=0$.
\subsection{Correlator $\langle n{\rt}\rangle$}
We now set $f=n$ and $\phi=n$ in order to compute the mixed propagator $\langle n{\rt}\rangle$, as
\begin{multline}
    (\partial_t+\bar{D}k^{2(m+1)})\,\langle{\rt}_{k}(t)n_{k'}(t')\rangle=\\=\Big\langle\frac{\delta n_{k'}(t')}{\delta n_{-k}(t)}\Big\rangle=\delta(k+k')\delta(t-t')\,.
\end{multline}
Plugging this result in Eq.~\eqref{eq:SD}, we find
\begin{equation}
\label{eq:Gdef}
\begin{split}
   &(\partial_t+\bar{D}k^{2(m+1)})\,G_k(t,t')=\delta(t-t')\\& \to G_k(t,t')=\theta(t-t')e^{-\bar{D} k^{2(m+1)} (t-t')}
\end{split} 
\end{equation}
defining the correlator through $\langle n_k(t){\rt}_{k'}(t')\rangle=2\pi\delta(k+k')G_k(t,t')$.
\subsection{Correlator $\langle n n\rangle$}
The correlator $\langle n n\rangle$ is computed by setting $f=n$ and $\phi={\rt}$ and where we introduce $\langle n_k(t){ n}_{k'}(t')\rangle=2\pi\delta(k+k')C_k(t,t')$, evolving as 
\begin{multline}
(\partial_t+\bar{D} k^{2(m+1)})\,C_k(t,t')=\\=2T\bar{\sigma}k^{2(m+1)}\,\theta(t)\,G_k(t',t)+c^0_2\,\delta(t-0^-)\,G_k(t',0^-),
\label{eq:Ceq}
\end{multline}
This is a forced equation, hence its solution is given by
\begin{equation}
\begin{split}
&C_k(t,t')=\int_0^t\dd se^{-\bar{D}k^{2(m+1)}(t-s)}\times\\&\times [2T\bar{\sigma}k^{2(m+1)}\,\theta(s)\,G_k(t',s)+c^0_2\,\delta(s-0^-)\,G_k(t',0^-)].
\end{split}
\end{equation}
Using the explicit solution~\eqref{eq:Gdef} for the $G$ propagator we find 
\begin{multline}
\,C_k(t,t')=\frac{T\bar{\sigma}}{\bar{D}}\,\Big(e^{-\bar{D}k^{2(m+1)}|t-t'|}-e^{-\bar{D}k^{2(m+1)}(t+t')}\Big)\\+c^0_2\,e^{-\bar{D}k^{2(m+1)}(t+t')}\,.
\end{multline}

It is interesting to observe that, considering thermal initial states $c^0_2=c_2^{\rm th}=\langle n^2\rangle^{\rm th}=T\bar{\chi}=T\bar{\sigma}/\bar{D}$, the propagator becomes time translational invariant, only depending of relative distance $t-t'$.

\section{Scaling function for quadrupole conservation.}
\begin{figure}[t]
\centering
\includegraphics[width=\linewidth]{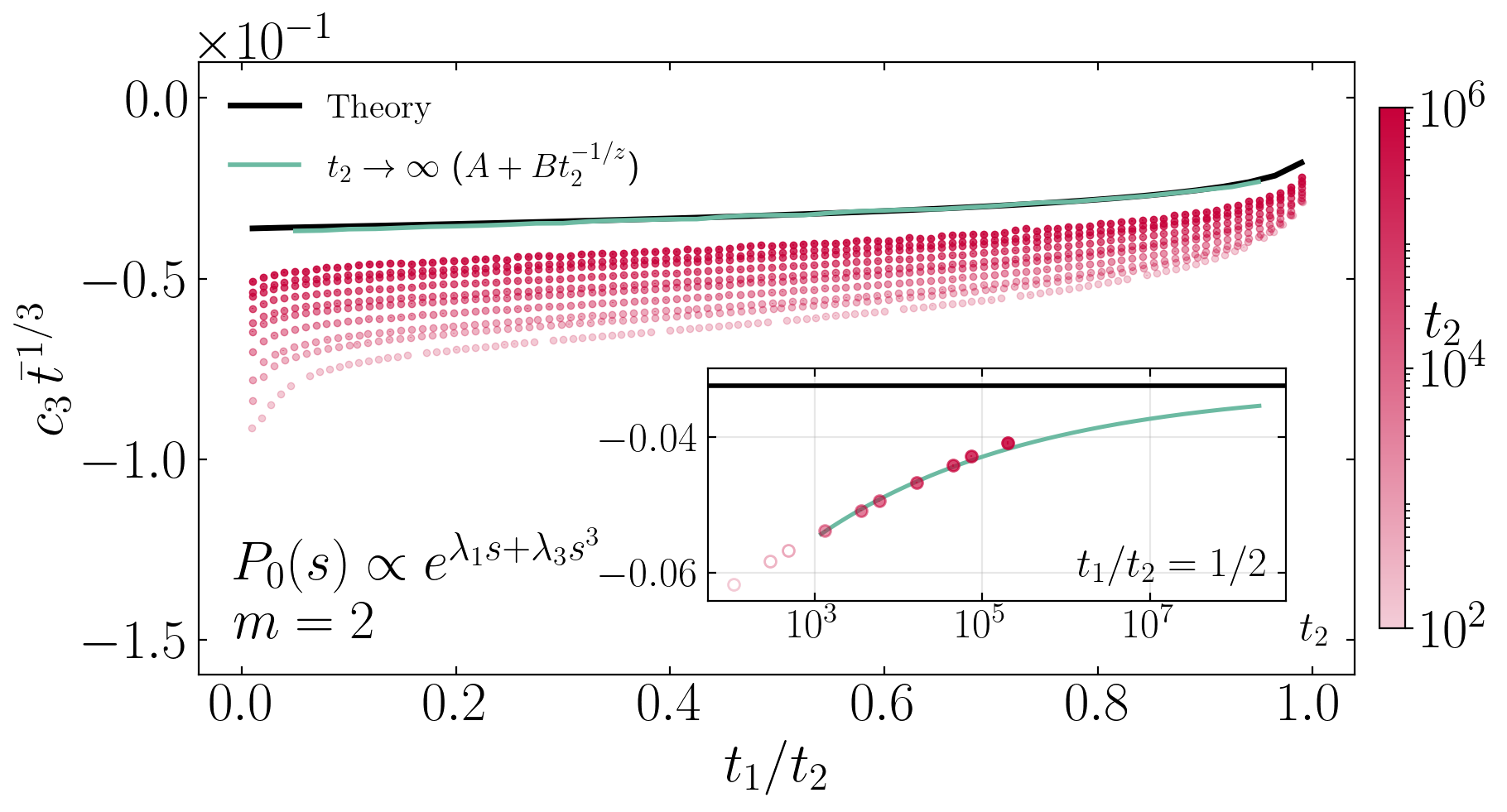}
\caption{\textbf{Scaling function for quadrupole conservation.} Smooth three-point function $c_3\,\bar t^{\,2/z}$ for $m=2$ ($2/z=1/3$) as a function of $t_1/t_2$, for different outer times $t_2$, starting from a skewed product state with $\langle s\rangle=0.05S$, $S=4$ and $10^5$ sites. Black line: tree-level prediction, Eq.~\eqref{eq:g3_general}. Green line: extrapolation of the data to $t_2\to\infty$, obtained by fitting $A+B\,t_2^{-1/z}$ at fixed $t_1/t_2$ to the data with $t_2\ge10^3$. Inset: rescaled three-point function at $t_1/t_2=1/2$ as a function of $t_2$.}
\label{fig:g3_m2}
\end{figure}
In this section we apply the extrapolation of the main text to quadrupole conservation, $m=2$ yielding $z=6$. We consider a skewed initial state at $\langle s\rangle=0.05S$, for which both the initial and the bulk vertices of Eq.~\eqref{eq:g3_general} contribute. The dominant contribution comes from the initial vertex $\propto c^0_3\,\rt(x,0)^3$, since the initial skewness is far from its thermal value.

Figure~\ref{fig:g3_m2} shows $c_3\,\bar t^{\,2/z}$ at the predicted exponent $2/z=1/3$. The curves have the asymmetric shape expected for a non-stationary initial state, but their amplitude still drifts towards the prediction as $t_2$ increases. At $t_1/t_2=1/2$, for instance, it goes from $\simeq-0.06$ at $t_2\sim10^2$ to $\simeq-0.04$ at $t_2=2\times10^5$ (inset). As for dipole conservation, we extrapolate to $t_2\to\infty$ by fitting $A+B\,t_2^{-1/z}$ at fixed $t_1/t_2$ to the data with $t_2\ge10^3$. The extrapolated curve agrees with the prediction, which contains no parameter fitted to three-point data, over the whole range of $t_1/t_2$. At the latest time $t_2=2\times10^5$, the data still differ from the asymptotic value, while their statistical error is negligible. We therefore attribute the remaining deviation to corrections to scaling. Reducing the correction below $10\%$ would require $t_2\gtrsim10^8$, far beyond the accessible times.

\end{document}